\documentclass[letterpaper]{article}
\usepackage{aaai2027}
\usepackage[hyphens]{url}
\usepackage{graphicx}
\usepackage{natbib}
\usepackage{caption}
\usepackage{amsmath}
\usepackage{amssymb}
\usepackage{amsthm}
\usepackage{booktabs}
\usepackage{multirow}
\usepackage{array}
\usepackage{tabularx}
\usepackage{makecell}
\usepackage{mathtools}
\usepackage{enumitem}
\usepackage{colortbl}
\usepackage{bm}
\usepackage[table]{xcolor}
\definecolor{myred}{RGB}{192,0,0}
\definecolor{myblue}{RGB}{0,0,172}
\definecolor{lightgray}{gray}{0.9}

\newtheorem{definition}{Definition}
\newtheorem{theorem}{Theorem}

\newtheorem{proposition}{Proposition}

\title{Revisiting Graph Collaborative Filtering: \\A Propagator-Conditioned Optimization Perspective}
\author{
    Lingfeng Liu\textsuperscript{\rm 1},
    Hongyu Gu\textsuperscript{\rm 2},
    Ying Sun\textsuperscript{\rm 3,4},
    Shijin Wang\textsuperscript{\rm 5,6},
    Chao Wang\textsuperscript{\rm 1,5}\protect\thanks{Chao Wang is the corresponding author.}
}
\affiliations{
    \textsuperscript{\rm 1}School of Artificial Intelligence and Data Science, University of Science and Technology of China, Hefei, China\\
    \textsuperscript{\rm 2}School of the Gifted Young, University of Science and Technology of China, Hefei, China\\
    \textsuperscript{\rm 3}The 63rd Research Institute, National University of Defense Technology, Nanjing, China\\
    \textsuperscript{\rm 4}National Key Laboratory of Big Data and Decision, Changsha, China\\
    \textsuperscript{\rm 5}State Key Laboratory of Cognitive Intelligence, Hefei, China\\
    \textsuperscript{\rm 6}iFLYTEK AI Research, Hefei, China\\
    lfliu@mail.ustc.edu.cn, ustc\_23ghy@mail.ustc.edu.cn, sunying@nudt.edu.cn,\\
    sjwang@iflytek.com, wangchaoai@ustc.edu.cn
}
\begin{document}

\maketitle

\begin{abstract}
Fixed graph propagation is widely used in graph collaborative filtering, yet its role is primarily understood from a representation-shaping perspective.
We investigate a complementary optimization-conditioning question: how does a fixed propagator affect the process through which recommendation preferences are learned?
To address this question, we introduce Propagator-Conditioned Optimization (PCO), which formulates fixed-propagator collaborative filtering as low-rank positive-semidefinite kernel learning over propagator-induced ranking measurements.
PCO characterizes three effects: the expected ranking margins induced before preference learning, the early row-wise gradient pressure jointly determined by the propagator and triplet sampler, and the joint geometry governing the conditioning of ranking comparisons.
Guided by these insights, we develop EQUIP, a no additional trainable parameters, plug-and-play propagator that leaves the loss, sampler, trainable factors, and auxiliary objectives unchanged.
Experiments on four public benchmarks validate PCO's predictions and show that EQUIP improves optimization conditioning and convergence, weakens exposure--gradient coupling, and maintains competitive recommendation accuracy.

\end{abstract}

\begin{links}
\link{Code}{https://github.com/LingFeng-Liu-AI/EQUIP}
\end{links}

\section{Introduction}

Collaborative filtering (CF) learns user preferences from observed user--item interactions through trainable representations and recommendation objectives~\cite{MatrixFactorizationKoren2009,wang2021personalized,chen2026learning}. Graph-based CF propagates collaborative signals over the interaction graph. LightGCN shows that fixed linear propagation can provide a strong backbone without feature transformations or nonlinear activations~\cite{LightGCNHe2020}, a design adopted by many graph CF models~\cite{ImprovingGraphLin2022,SimGCLYu2022}. Many share the form $E=PZ$, where $Z$ contains trainable user and item factors and the fixed, data-dependent propagator $P$ produces recommendation embeddings $E$. Beyond shaping collaborative representations, how does $P$ affect the optimization of preference learning?
\begin{figure}[!t]
    \centering

    \includegraphics[width=\columnwidth]{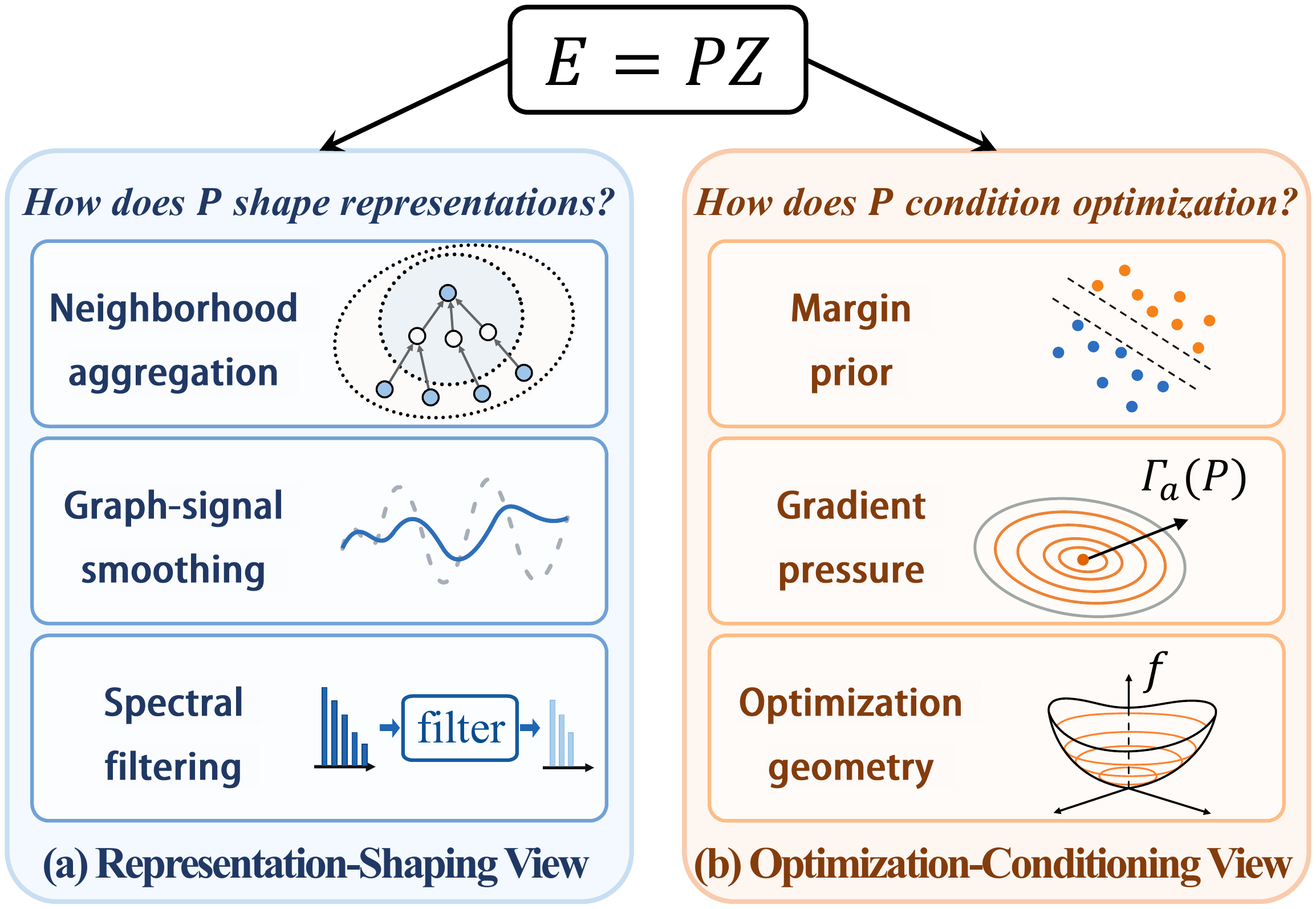}
    \caption{
    Two views of the fixed-propagator form $E=PZ$: representation shaping and optimization conditioning.
    }
    \label{fig:introduction}
\end{figure}

Existing studies primarily adopt a \emph{representation-shaping} view, characterizing collaborative signals through neighborhood aggregation, graph-signal smoothing, and spectral filtering~\cite{OnManipulatingSignalsGuo2023,DoWeReallyNeedGraphConvolutionZhang2024}. Other studies improve graph CF through new training objectives or propagation rules~\cite{SGLWu2021,wu2026vissearch,wu2026promsa,OnManipulatingSignalsGuo2023}, but offer limited understanding of how the propagator interacts with the learning objective. Although fixed, $P$ transforms $Z$ before evaluating scores and ranking losses. Thus, $P$ determines the relational coordinates through which gradients act and need not be optimization-neutral. Figure~\ref{fig:introduction} illustrates this complementary \emph{optimization-conditioning} view.

\begin{table*}[t]
\centering
\normalsize
\begin{tabular}{l|l|c}
\noalign{\hrule height 0.8pt}
\textbf{Propagator family} & \textbf{Representative models} & \textbf{Effective propagator $P$} \\
\hline
Identity features & MF, UltraGCN & $I_n$ \\
\hline
Mean graph propagation & LightGCN, NCL, SimGCL, SCCF, LightCCF & $\frac{1}{K+1}\sum_{k=0}^{K}\widetilde A^k$ \\
\hline
Reweighted graph propagation & LightGCN++ & $\gamma I_n+\frac{1-\gamma}{K}\sum_{k=1}^{K}(D^{-\alpha}AD^{-\beta})^k$ \\
\hline
Polynomial graph filtering & JGCF & $\mathrm{Poly}(\widetilde A)$ \\
\hline
Continuous graph propagation & LightGODE & $\mathrm{ODE}(\widetilde A)$ \\
\noalign{\hrule height 0.8pt}
\end{tabular}
\caption{
Fixed-propagator view of representative collaborative filtering backbones. Models in the same row share the same main or inference-time propagation backbone, although their training objectives and auxiliary modules may differ.
}
\label{tab:unified_propagators}
\end{table*}

The \emph{optimization-conditioning} view raises three challenges. First, before preference learning, overlap between propagator rows may induce nonzero margins between a user's positive and negative items, potentially imposing a \emph{pre-learning margin prior} unsupported by the observed signal. Second, during early optimization, the propagator and triplet sampler jointly allocate gradient energy across user and item factor rows. Frequently exposed entities—often highly active users or popular items~\cite{liu2026rethinking,DBLP:journals/ipm/ZhaoTZGZ25}—may receive disproportionately large updates, producing anisotropic factor learning. Third, ranking triplets share a propagator-induced geometry: redundant or imbalanced relational directions can cause poor conditioning and unequal optimization rates. These challenges concern the learning signal's initial direction, row-wise allocation, and joint geometry, which the \emph{representation-shaping} view alone does not explain.

We introduce \emph{Propagator-Conditioned Optimization} (PCO), which formulates fixed-propagator CF as low-rank positive-semidefinite kernel learning over propagator-induced ranking measurements. It links the three challenges to the expected pre-learning margin, early row-wise gradient pressure, and joint triplet geometry. The resulting design principles yield the \emph{EQUilibrated Inter-type Propagator} (EQUIP): prior-neutral inter-type support eliminates expected initialization margins, sampler-aware normalization weakens exposure--gradient coupling, and regularized polar equalization balances active relational modes while controlling scale. EQUIP changes only the fixed propagator, adds no trainable parameters, and leaves the loss, sampler, trainable factors, and auxiliary objectives unchanged. Experiments on four public benchmarks validate PCO's predictions and show that EQUIP improves conditioning and convergence while maintaining competitive recommendation accuracy as a plug-and-play backbone.

Our contributions are summarized as follows:
\begin{itemize}
\item We introduce PCO, a unified optimization-level framework for fixed-propagator collaborative filtering based on propagator-induced ranking measurements.
\item We characterize the effects of a fixed propagator on pre-learning margins, early row-wise gradient allocation, and the joint conditioning of ranking comparisons, deriving three corresponding design principles.
\item We instantiate these principles with EQUIP, a plug-and-play propagator with no additional trainable parameters, and validate its benefits on four public benchmarks.
\end{itemize}

\section{Preliminaries}
\label{sec:preliminaries}

We briefly introduce implicit-feedback collaborative filtering~\cite{wang2023setrank} and graph-based embedding propagation~\cite{icde25,zhao2025towards,dkgf}.

\paragraph{Implicit-feedback collaborative filtering}
Let $\mathcal{U}$ and $\mathcal{I}$ denote the sets of $M$ users and $N$ items, respectively, and let $\mathcal{R}\subseteq\mathcal{U}\times\mathcal{I}$ contain the observed user--item interactions.
Embedding-based CF~\cite{wang2026face,xu2026beyond} represents each user $u$ and item $i$ with $e_u,e_i\in\mathbb{R}^d$ and predicts their preference score by
$\hat y_{ui}=e_u^\top e_i$.
For pairwise ranking, a training triplet $\tau=(u,i,j)$ consists of an observed item $i$ and a sampled unobserved item $j$ for user $u$.
The embeddings are commonly optimized with the Bayesian Personalized Ranking loss~\cite{BPRRendle2009}.
Matrix factorization (MF)~\cite{MatrixFactorizationKoren2009} directly treats the user and item embeddings as trainable parameters and learns them with this recommendation objective.

\paragraph{Graph collaborative filtering}
Graph CF models additionally propagate trainable embeddings over the user--item interaction graph before computing recommendation scores.
Let $A$ denote the bipartite adjacency matrix induced by $R$, $D$ its degree matrix, and $\widetilde{A}=D^{-1/2}AD^{-1/2}$ the symmetrically normalized adjacency matrix.
Taking LightGCN~\cite{LightGCNHe2020} as a representative backbone, its layer-wise propagation is $E^{(k+1)}=\widetilde{A}E^{(k)}$, starting from trainable base embeddings $E^{(0)}$.
The final CF embeddings are obtained by combining different propagation depths, $E=\sum_{k=0}^{K}\alpha_kE^{(k)}$, where $\alpha_k$ is typically set to $1/(K+1)$.

\section{Propagator-Conditioned Optimization}
\label{sec:pco}

We introduce Propagator-Conditioned Optimization (PCO) by first establishing a common training form for fixed-propagator collaborative filtering.

\paragraph{Fixed-propagator CF}
Consider an embedding-based recommender~\cite{liu2025chord,liu2026race} with $n=M+N$ user and item entities.
Let $Z\in\mathbb{R}^{n\times d}$ contain their trainable factors and let $P\in\mathbb{R}^{n\times n}$ be a fixed data-dependent propagator.
The user and item CF embeddings used for recommendation are
\begin{equation}
E=PZ.
\label{eq:fixed_prop_form}
\end{equation}
This form covers a broad class of CF backbones (Table~\ref{tab:unified_propagators}). MF uses $P=I_n$, so $Z$ directly stores user and item embeddings. A $K$-layer LightGCN computes $E=\sum_{k=0}^{K}\alpha_k\widetilde A^k E^{(0)}$, equivalent to Eq.~\eqref{eq:fixed_prop_form} with $P_{\mathrm{LGCN}}=\sum_{k=0}^{K}\alpha_k\widetilde A^k$ and $Z=E^{(0)}$. Many recent methods likewise combine a fixed propagator, trainable factors, and a recommendation objective~\cite{SimGCLYu2022,ImprovingGraphLin2022}.

\paragraph{From recommendation scores to ranking measurements}
Every recommendation score is computed after propagation.
The $v$-th row $p_v$ of $P$ can be interpreted as the \emph{relational feature} of entity $v$.
The corresponding CF embedding is $e_v=p_vZ$, and the predicted preference score for user $u$ and item $i$ is $\hat y_{ui}=p_uZZ^\top p_i^\top$.
Accordingly, for a user--item training triplet $\tau=(u,i,j)$, define $x_\tau=p_i-p_j$ and $\Theta=ZZ^\top\succeq0$.
The ranking margin can then be written as
\begin{equation}
\begin{aligned}
\Delta_\tau(\Theta;P)
&=p_u\Theta x_\tau^\top
 =\langle C_\tau(P),\Theta\rangle,\\
C_\tau(P)
&=\frac12\left(
p_u^\top x_\tau+x_\tau^\top p_u
\right).
\end{aligned}
\label{eq:pco_measurement}
\end{equation}

Here, $C_\tau(P)$ is the ranking measurement induced by the relational features of the user, positive item, and negative item.
Thus, even with the same recommendation loss and training triplets, different propagators expose the trainable factors to different ranking measurements.

\begin{definition}[Propagator-Conditioned Optimization]
\label{def:pco}
Given a fixed propagator $P$, a recommendation triplet set $\mathcal T$, and a pairwise ranking loss $\ell$, we define
\emph{Propagator-Conditioned Optimization} (PCO) as
\begin{equation}
\min_{\mathclap{\substack{
  \Theta\succeq0\\
  \operatorname{rank}(\Theta)\le d
}}}
F_P(\Theta)
=
\frac{1}{|\mathcal T|}\sum_{\tau\in\mathcal T}
\ell\!\left(
 \Delta_\tau(\Theta;P)
\right)
+\frac{\lambda}{2}\operatorname{Tr}(\Theta).
\label{eq:pco_objective}
\end{equation}
\end{definition}

PCO preserves the recommender and training procedure: $\Theta=ZZ^\top$ recovers $E=PZ$, and $\operatorname{Tr}(\Theta)=\|Z\|_F^2$ recovers factor regularization. It exposes how the fixed propagator determines ranking measurements for preference learning.

\paragraph{Pre-learning margin prior}
Before preference learning, propagation can create systematic overlap among the relational features of a user, positive item, and negative item even when $Z$ is randomly initialized.
The abbreviated theorem statements below retain the consequences used in the main text.\footnote{Complete statements, assumptions, proofs, and auxiliary results—including local curvature, rank-compatible factorized geometry, local PL inequalities, and local linear convergence—are provided in the official code repository.}

\begin{theorem}[Pre-learning recommendation margin]
\label{thm:margin_prior}
Suppose the entries of $Z_0\in\mathbb{R}^{n\times d}$ are independent, have zero mean, and have common variance $\sigma^2$. Then, for every user--positive--negative triplet $\tau=(u,i,j)$,
\begin{equation}
\mathbb{E}\!\left[\Delta_\tau(Z_0Z_0^\top;P)\right] = d\sigma^2 \left\langle p_u,p_i-p_j\right\rangle .
\label{eq:margin_prior}
\end{equation}
\end{theorem}

The expected initial margin is determined by propagator overlap, not learned preferences. A nonzero prior can carry useful graph signals, but an uncontrolled propagator may impose signed rankings unsupported by observed interactions. We therefore control normalized overlap in Eq.~\eqref{eq:margin_prior} and test whether strong initialization priors persist in later rankings.

\paragraph{Early row-wise gradient pressure}
The initial margin describes what the recommender predicts before training, but not how its user and item factors begin to update.
For the single-triplet loss $g_\tau(Z)=\ell(\Delta_\tau(ZZ^\top;P))$, differentiation with respect to the $a$-th factor row gives
\begin{equation}
\nabla_{z_a}g_\tau(Z) = \ell'\left(\Delta_\tau(ZZ^\top;P)\right) \left( p_{u,a}x_\tau+x_{\tau,a}p_u \right)Z .
\label{eq:single_row_gradient}
\end{equation}
This motivates the row-wise pressure
\begin{equation}
\Gamma_a(P) = \frac{1}{|\mathcal T|} \sum_{\tau\in\mathcal T} \left\| p_{u,a}x_\tau+x_{\tau,a}p_u \right\|_2^2,
\label{eq:row_pressure}
\end{equation}
which measures how frequently and strongly factor row $a$ is activated by the propagator and the triplet sampler.

\begin{theorem}[Early row-wise gradient pressure]
\label{thm:row_pressure}
Let a triplet be sampled uniformly from $\mathcal T$, and let $Z_0=\sigma W$, where the entries of $W$ are independent, have zero mean and unit variance, and have uniformly bounded fourth moments.
If $\ell'$ is bounded and locally Lipschitz at zero, then, as $\sigma\rightarrow0$,
\begin{equation}
\mathbb{E}_{\tau,W}\left[ \|\nabla_{z_a}g_\tau(\sigma W)\|_2^2 \right] = d\sigma^2\ell'(0)^2\Gamma_a(P) + O(\sigma^4).
\label{eq:row_pressure_asymptotic}
\end{equation}
\end{theorem}

Thus, $\Gamma_a(P)$ gives the leading-order initial gradient energy of user or item factor $a$, jointly determined by propagation and triplet exposure. Strong exposure--pressure coupling can concentrate updates on frequently activated entities and produce anisotropic factor learning, motivating exposure-aware allocation and comparisons with embedding isotropy and long-tail exposure.

\paragraph{Joint triplet geometry and optimization conditioning}
Row-wise pressure describes where early gradient energy is allocated, but not how different user--item comparisons interact.
To retain this cross-triplet structure, define
$K_P(H) = \frac{1}{|\mathcal T|} \sum_{\tau\in\mathcal T} \langle C_\tau(P),H\rangle C_\tau(P)$ and
$\mathcal H_P = \operatorname{span}\{C_\tau(P):\tau\in\mathcal T\}$.
The operator $K_P$ records both the energy of individual ranking measurements and their alignment across training triplets.
Let $J_P(Z)$ denote the Jacobian, with respect to $Z$, of the vector of margins $\{\Delta_\tau(ZZ^\top;P)\}_{\tau\in\mathcal T}$.

\begin{theorem}[Propagator-conditioned ranking geometry]
\label{thm:pco_geometry}
Suppose the entries of $Z_0$ are independent, have zero mean, and have common variance $\sigma^2$.
The expected initial margin-tangent geometry of the factorized recommender satisfies
\begin{equation}
\operatorname{spec}_{+}\left( \mathbb{E}\left[ \frac{1}{|\mathcal T|} J_P(Z_0)J_P(Z_0)^\top \right] \right) = 4d\sigma^2\operatorname{spec}_{+}(K_P).
\label{eq:pco_tangent_gram}
\end{equation}
If $\ell$ is twice differentiable and $0<\alpha\le\ell''(\Delta_\tau(\Theta;P))\le\beta$ for all training triplets in the margin region under consideration, then every symmetric direction $H$ satisfies
\begin{equation}
\alpha\langle H,K_P(H)\rangle \le \nabla^2F_P(\Theta)[H,H] \le \beta\langle H,K_P(H)\rangle .
\label{eq:pco_hessian_sandwich}
\end{equation}
Consequently, the smoothness-to-curvature ratio of the lifted recommendation objective on $\mathcal H_P$ is at most
\begin{equation}
\frac{\beta\lambda_{\max}(K_P)}{\alpha\lambda_{\min}^{+}(K_P)}.
\label{eq:pco_condition_bound}
\end{equation}
\end{theorem}

Equation~\eqref{eq:pco_tangent_gram} connects the closed-form PCO operator to the factorized recommender optimized in practice: apart from initialization scale, they have the same active ranking directions and spectral imbalance.
Equation~\eqref{eq:pco_hessian_sandwich} further shows that these directions govern the smoothness and restricted curvature of the ranking objective.
A large spectral disparity in $K_P$ therefore indicates poorly balanced user--item comparisons, along which optimization may progress at different rates.

Under restricted injectivity and quotient nondegeneracy, the same operator geometry lower-bounds the quotient curvature of the practical factorized objective, yielding a local PL inequality and local linear convergence.
This motivates testing whether a smaller active condition number predicts faster ranking-loss reduction and fewer epochs to reach a common recommendation-quality threshold.

\paragraph{From analysis to propagator design principles}
The three results characterize complementary aspects of recommendation learning: Eq.~\eqref{eq:margin_prior} describes the direction of the signal before preference learning, $\Gamma_a(P)$ its early allocation across user and item factors, and $K_P$ its joint coupling across ranking triplets.
Their scales and shapes must be distinguished.
Rescaling $P\mapsto cP$ multiplies the expected margin prior by $c^2$ and both $\Gamma_a(P)$ and $K_P$ by $c^4$, while leaving the nonzero condition number of $K_P$ unchanged.
PCO therefore yields three propagator design principles: control pre-learning margins, allocate early gradient pressure with exposure awareness, and balance active relational directions without introducing arbitrary propagator scale.

\section{A Minimal Instantiation: EQUIP}
\label{sec:equip}

We instantiate the preceding propagator design principles with the \emph{EQUilibrated Inter-type Propagator} (EQUIP).
EQUIP is a plug-and-play replacement for the fixed propagator of a host recommendation backbone, rather than a new recommendation objective.
When applying EQUIP, we keep the backbone's ranking loss, triplet sampler, trainable user and item factors $Z$, regularization, auxiliary objectives, and optimization procedure unchanged, and replace only its propagator $P$.
This controlled construction allows us to examine whether the optimization effects predicted by PCO can be observed in practical recommendation training \citep[for GUI-agent learning, see][]{gu2026successfailurelengthawarecontrastive,zhang2026omegausebuildinggeneralpurposegui}.

\paragraph{Controlled pre-learning margins}
The first principle calls for controlling propagator-induced margins before preference learning; it does not require every useful propagator to produce zero such margins.
For EQUIP, we choose zero expected pre-learning margins as a clean experimental control that isolates this factor in the subsequent validation of PCO.
Specifically, we restrict the propagator to the symmetric inter-type family $P(B)=\bigl[\begin{smallmatrix}0 & B \\ B^\top & 0\end{smallmatrix}\bigr]$ for $B\in\mathbb{R}^{M\times N}$.

\paragraph{Exposure-aware normalization}
The second principle concerns how early gradient pressure is allocated under the training sampler.
Let $\pi_U(u)=\Pr(U=u)$, $\pi_I^+(v)=\Pr(i=v)$, and $\pi_I^-(v)=\Pr(j=v)$ denote the marginal exposure probabilities induced by the backbone's original triplet sampler.
On their active support, define $D_U=\operatorname{diag}(\pi_U)$ and $D_I=\operatorname{diag}(\pi_I^++\pi_I^-)$.
We form the exposure-normalized interaction matrix $A_\pi=D_U^{-1/2}RD_I^{-1/2}$.
This normalization reduces coordinate activation's dependence on sampling frequency but neither requires nor guarantees identical row-wise pressures: relational mixing and triplet dependencies can still affect $\Gamma_a(P)$.

\begin{table}[t]
\centering
\small
\setlength{\tabcolsep}{4.75pt}
\begin{tabular}{lrrrr}
\toprule
\textbf{Dataset} & \textbf{\#Users} & \textbf{\#Items} & \textbf{\#Interactions} & \textbf{Sparsity} \\
\midrule
Douban-book & 9,309 & 15,472 & 723,484 & 99.498\% \\
Amazon-kindle & 14,357 & 15,886 & 367,478 & 99.839\% \\
Amazon-book & 52,644 & 91,600 & 2,984,108 & 99.938\% \\
Tmall & 47,940 & 41,168 & 2,617,702 & 99.867\% \\
\bottomrule
\end{tabular}
\caption{Statistics of the experimental datasets.}
\label{tab:datasets}
\end{table}

\begin{table*}[!t]
\centering
\small
\setlength{\tabcolsep}{2.65pt}
\newcommand{\std}[1]{\textsubscript{\scriptsize\textpm{}#1}}
\begin{tabular}{
            @{}
            >{\columncolor{white}[0pt][\tabcolsep]}l
            *{7}{c} >{\columncolor{white}[\tabcolsep][0pt]}c
            @{}
        }
            \toprule

            & \multicolumn{2}{c}{\textbf{Douban-book}}
            & \multicolumn{2}{c}{\textbf{Amazon-kindle}}
            & \multicolumn{2}{c}{\textbf{Amazon-book}}
            & \multicolumn{2}{c}{\textbf{Tmall}}
            \\

            \cmidrule(lr){2-3}
            \cmidrule(lr){4-5}
            \cmidrule(lr){6-7}
            \cmidrule(lr){8-9}

            \textbf{Method}
            & \textbf{MRR@10} & \textbf{NDCG@10}
            & \textbf{MRR@10} & \textbf{NDCG@10}
            & \textbf{MRR@10} & \textbf{NDCG@10}
            & \textbf{MRR@10} & \textbf{NDCG@10}
            \\

            \midrule

            MF
            & 0.1827\std{0.0034}
            & 0.0941\std{0.0016}
            & 0.1106\std{0.0012}
            & 0.0868\std{0.0020}
            & 0.0702\std{0.0011}
            & 0.0397\std{0.0007}
            & 0.0581\std{0.0010}
            & 0.0276\std{0.0003}
            \\

            NGCF
            & 0.1838\std{0.0021}
            & 0.0952\std{0.0017}
            & 0.1012\std{0.0014}
            & 0.0797\std{0.0009}
            & 0.0691\std{0.0015}
            & 0.0384\std{0.0004}
            & 0.0620\std{0.0007}
            & 0.0294\std{0.0006}
            \\

            SGL
            & 0.2232\std{0.0023}
            & 0.1202\std{0.0019}
            & 0.1428\std{0.0024}
            & 0.1111\std{0.0021}
            & 0.0957\std{0.0016}
            & 0.0542\std{0.0006}
            & 0.0772\std{0.0012}
            & 0.0372\std{0.0009}
            \\

            LightGCL
            & 0.2170\std{0.0031}
            & 0.1158\std{0.0023}
            & 0.1432\std{0.0026}
            & 0.1102\std{0.0015}
            & 0.0960\std{0.0010}
            & 0.0542\std{0.0013}
            & 0.0735\std{0.0016}
            & 0.0354\std{0.0004}
            \\

            SCCF
            & 0.2454\std{0.0059}
            & 0.1315\std{0.0022}
            & 0.1439\std{0.0018}
            & 0.1113\std{0.0014}
            & 0.1099\std{0.0016}
            & 0.0623\std{0.0008}
            & 0.0971\std{0.0024}
            & 0.0467\std{0.0010}
            \\

            \cmidrule(lr){1-9}

            UltraGCN
            & 0.2154\std{0.0025}
            & 0.1161\std{0.0023}
            & 0.1329\std{0.0023}
            & 0.1035\std{0.0024}
            & 0.0847\std{0.0011}
            & 0.0478\std{0.0007}
            & 0.0801\std{0.0020}
            & 0.0390\std{0.0008}
            \\

            JGCF
            & 0.2249\std{0.0024}
            & 0.1199\std{0.0027}
            & 0.1672\std{0.0041}
            & 0.1267\std{0.0022}
            & 0.1210\std{0.0016}
            & 0.0687\std{0.0012}
            & 0.0913\std{0.0014}
            & 0.0441\std{0.0009}
            \\

            LightGODE
            & 0.2193\std{0.0040}
            & 0.1168\std{0.0023}
            & 0.1367\std{0.0032}
            & 0.1048\std{0.0021}
            & 0.1059\std{0.0021}
            & 0.0600\std{0.0014}
            & 0.0853\std{0.0014}
            & 0.0409\std{0.0010}
            \\

            LightGCN++
            & 0.2217\std{0.0027}
            & 0.1179\std{0.0028}
            & 0.1451\std{0.0033}
            & 0.1136\std{0.0015}
            & 0.0952\std{0.0021}
            & 0.0539\std{0.0013}
            & 0.0752\std{0.0016}
            & 0.0359\std{0.0005}
            \\

            LighterGCN
            & 0.2247\std{0.0040}
            & 0.1194\std{0.0018}
            & 0.1421\std{0.0031}
            & 0.1066\std{0.0025}
            & 0.0895\std{0.0013}
            & 0.0501\std{0.0009}
            & 0.0717\std{0.0014}
            & 0.0341\std{0.0007}
            \\

            \cmidrule(lr){1-9}

            LightGCN
            & 0.2245\std{0.0052}
            & 0.1194\std{0.0025}
            & 0.1296\std{0.0023}
            & 0.1007\std{0.0022}
            & 0.0989\std{0.0010}
            & 0.0554\std{0.0009}
            & 0.0740\std{0.0014}
            & 0.0358\std{0.0009}
            \\

            {\textbf{EQUIP}}$^{*}$
            & \textbf{0.2815}\std{0.0057}
            & \textbf{0.1470}\std{0.0021}
            & \textbf{0.1742}\std{0.0036}
            & \textbf{0.1305}\std{0.0031}
            & \textbf{0.1304}\std{0.0032}
            & \textbf{0.0752}\std{0.0017}
            & \textbf{0.1006}\std{0.0014}
            & \textbf{0.0492}\std{0.0011}
            \\

            \rowcolor{black!10}
            \textit{Improvement}
            & +25.39\%
            & +23.12\%
            & +34.41\%
            & +29.59\%
            & +31.85\%
            & +35.74\%
            & +35.95\%
            & +37.43\%
            \\

            \midrule

            NCL
            & 0.2153\std{0.0035}
            & 0.1131\std{0.0014}
            & 0.1347\std{0.0014}
            & 0.1050\std{0.0015}
            & 0.0990\std{0.0018}
            & 0.0586\std{0.0006}
            & 0.0780\std{0.0011}
            & 0.0382\std{0.0008}
            \\

            {\textbf{EQUIP-NCL}}$^{*}$
            & \textbf{0.2887}\std{0.0064}
            & \textbf{0.1508}\std{0.0028}
            & \textbf{0.1825}\std{0.0031}
            & \textbf{0.1342}\std{0.0031}
            & \textbf{0.1367}\std{0.0016}
            & \textbf{0.0765}\std{0.0012}
            & \textbf{0.1032}\std{0.0012}
            & \textbf{0.0505}\std{0.0009}
            \\

            \rowcolor{black!10}
            \textit{Improvement}
            & +34.09\%
            & +33.33\%
            & +35.49\%
            & +27.81\%
            & +38.08\%
            & +30.55\%
            & +32.31\%
            & +32.20\%
            \\

            \midrule

            SimGCL
            & 0.2350\std{0.0043}
            & 0.1258\std{0.0014}
            & 0.1496\std{0.0033}
            & 0.1138\std{0.0028}
            & 0.1038\std{0.0021}
            & 0.0588\std{0.0012}
            & 0.0824\std{0.0019}
            & 0.0393\std{0.0009}
            \\

            {\textbf{EQUIP-SimGCL}}$^{*}$
            & \textbf{0.2849}\std{0.0056}
            & \textbf{0.1484}\std{0.0017}
            & \textbf{0.1817}\std{0.0018}
            & \textbf{0.1354}\std{0.0016}
            & \textbf{0.1391}\std{0.0032}
            & \textbf{0.0790}\std{0.0015}
            & \textbf{0.1033}\std{0.0018}
            & \textbf{0.0493}\std{0.0010}
            \\

            \rowcolor{black!10}
            \textit{Improvement}
            & +21.23\%
            & +17.97\%
            & +21.46\%
            & +18.98\%
            & +34.01\%
            & +34.35\%
            & +25.36\%
            & +25.45\%
            \\

            \midrule

            LightCCF
            & 0.2315\std{0.0055}
            & 0.1235\std{0.0026}
            & 0.1420\std{0.0024}
            & 0.1095\std{0.0024}
            & 0.1197\std{0.0014}
            & 0.0674\std{0.0009}
            & 0.0843\std{0.0015}
            & 0.0401\std{0.0005}
            \\

            {\textbf{EQUIP-LightCCF}}$^{*}$
            & \textbf{0.2892}\std{0.0052}
            & \textbf{0.1508}\std{0.0020}
            & \textbf{0.1831}\std{0.0024}
            & \textbf{0.1345}\std{0.0014}
            & \textbf{0.1402}\std{0.0022}
            & \textbf{0.0787}\std{0.0009}
            & \textbf{0.1039}\std{0.0011}
            & \textbf{0.0500}\std{0.0010}
            \\

            \rowcolor{black!10}
            \textit{Improvement}
            & +24.92\%
            & +22.11\%
            & +28.94\%
            & +22.83\%
            & +17.13\%
            & +16.77\%
            & +23.25\%
            & +24.69\%
            \\

            \bottomrule
        \end{tabular}
\caption{
        Overall recommendation performance.
        Methods marked with $^*$ are our proposed methods and achieve
        statistically significant improvements
        ($p<0.05$, two-tailed $t$-test).
    }
\label{tab:results}
\end{table*}

\begin{figure*}[!t]
    \centering
    \includegraphics[width=0.95\textwidth]{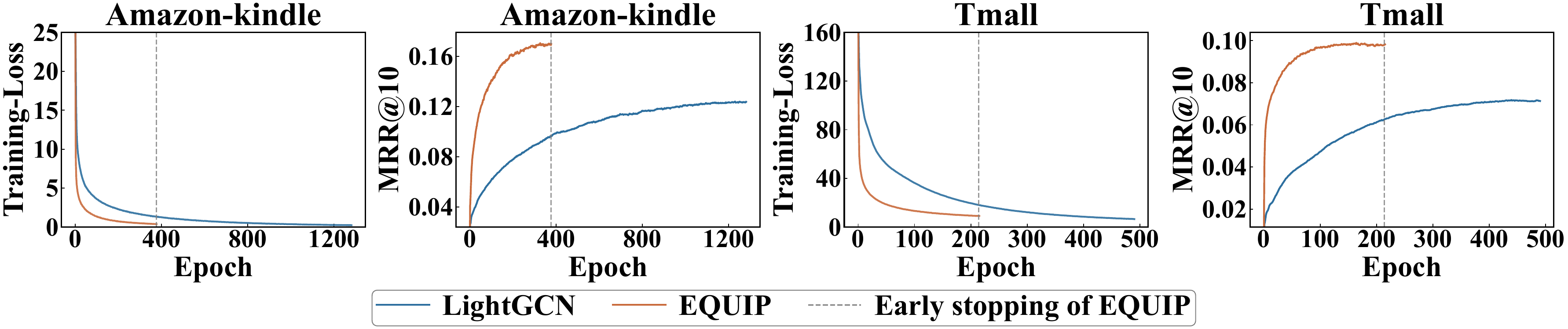}
    \caption{
    Training dynamics of EQUIP and LightGCN on Amazon-kindle and Tmall. Results on Douban-book and Amazon-book exhibit the same qualitative trend and are omitted due to space limitations.
    }
    \label{fig:loss_curve}
\end{figure*}

\paragraph{Balanced active relational directions}
To reduce gain disparities among active relational directions while avoiding an uncontrolled propagator scale, we apply a regularized polar map to $A_\pi$:
$
B_\eta = A_\pi(A_\pi^\top A_\pi+\eta I_N)^{-1/2}$ and $
P_{\mathrm{EQUIP}} =
\begin{bmatrix}
0 & B_\eta \\
B_\eta^\top & 0
\end{bmatrix}$,
where $\eta>0$ .
The regularization parameter $\eta$ stabilizes directions associated with small singular values and controls the scale of the resulting propagation.
For $Z=[Z_U^\top,Z_I^\top]^\top$, EQUIP produces the user and item CF embeddings $E_U=B_\eta Z_I$ and $E_I=B_\eta^\top Z_U$.

\begin{proposition}[Core properties of EQUIP]
\label{prop:equip_guarantees}
Assume that the sampler marginals are positive on the active support and that $\Pr(i=j)=0$.
For every recommendation triplet $\tau=(u,i,j)$, EQUIP satisfies
$\mathbb{E}\left[
\Delta_\tau(Z_0Z_0^\top;P_{\mathrm{EQUIP}})
\right]=0,
B_\eta=U h_\eta(\Sigma)V^\top,
h_\eta(s)=\frac{s}{\sqrt{s^2+\eta}},
\|P_{\mathrm{EQUIP}}\|_2 \le 1,$
where $A_\pi=U\Sigma V^\top$.
With exact exposure diagonals, the normalized sampled-user indicator has identity second moment, and each coordinate of the normalized positive-minus-negative item indicator has unit second moment.
For any two positive singular values of $A_\pi$, the ratio of their images under $h_\eta$ is no larger than their original ratio, and strictly smaller for unequal values.
\end{proposition}

The proposition establishes the properties required for the controlled instantiation.
Inter-type support removes the expected initialization margin so that its downstream effect can be tested separately.
Exposure normalization removes marginal frequency imbalance at the coordinate level, although the resulting pressures may still reflect graph mixing and sampler dependence.
The regularized polar map controls operator scale and compresses disparities among active singular directions.
These properties provide a compact construction for testing whether the three PCO quantities predict optimization and recommendation behavior.

\paragraph{Matrix-free implementation}
EQUIP does not explicitly form $A_\pi^\top A_\pi$, its inverse square root, or the dense matrix $B_\eta$.
We apply $(A_\pi^\top A_\pi+\eta I_N)^{-1/2}$ using a fixed-order Chebyshev approximation that requires only sparse multiplications by $A_\pi$ and $A_\pi^\top$.
With a $K$-term approximation, the time and memory costs are $O(K|R|d)$ and $O(|R|+(M+N)d)$ \citep[for AI carbon accounting, see][]{zhang2026unveiling,zhang2026fairer}.

\begin{figure*}[t]
    \centering
    \includegraphics[
        width=0.94\textwidth
    ]{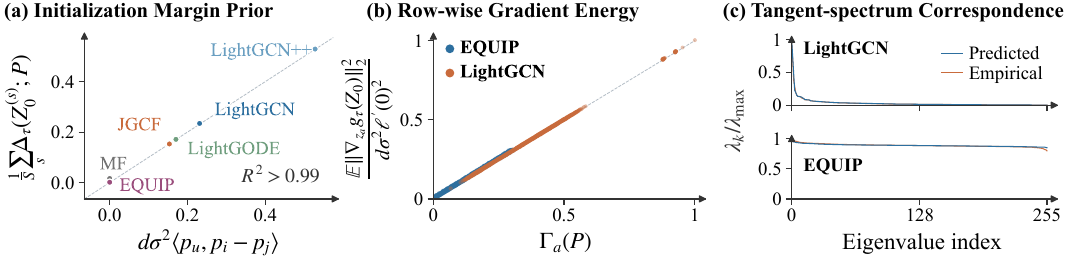}
    \includegraphics[
        width=0.94\textwidth
    ]{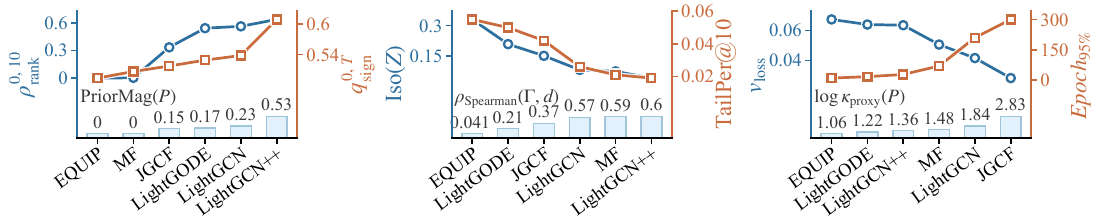}
    \caption{
    Theory-to-practice validation and cross-backbone prediction.
    The upper row verifies the closed-form correspondences between PCO quantities and their Monte Carlo estimates at initialization.
    The lower row tests whether the corresponding diagnostics predict later factorized-training behavior across six backbones.
    Columns (a)--(c) respectively examine the initialization prior, row-wise gradient pressure, and operator conditioning.
    In each lower panel, bars show the PCO diagnostic and determine the model ordering.
    }
    \label{fig:theory_to_practice_validation}
\end{figure*}

\section{Experiments}
\label{sec:experimental}

\subsection{Experimental Setup}
\label{sec:exp_setup}

\paragraph{Datasets and protocols.}
We evaluate on Douban-book~\cite{SimGCLYu2022}, Amazon-kindle~\cite{SGLWu2021}, Amazon-book, and Tmall (Table~\ref{tab:datasets}). Following the standard 10-core setting, each user's interactions are split $8{:}1{:}1$ into training, validation, and test sets. All models use only the training split for training and constructing graphs, propagators, and other data-dependent components. We report MRR@10 and NDCG@10 under full ranking.

\paragraph{Baselines.}
We compare EQUIP with three groups of methods:
(1) general CF models, including MF~\cite{MatrixFactorizationKoren2009}, NGCF~\cite{NeuralGraphWang2019}, SGL~\cite{SGLWu2021}, LightGCL~\cite{LightgclCai2023}, and SCCF~\cite{UnifyingGraphWU2024};
(2) efficient LightGCN variants, including UltraGCN~\cite{UltraGCNMao2021}, JGCF~\cite{OnManipulatingSignalsGuo2023}, LightGODE~\cite{DoWeReallyNeedGraphConvolutionZhang2024}, LightGCN++~\cite{RevisitingLightGCNLee2024}, and LighterGCN~\cite{Lighter-XZheng2025};
and (3) backbone-replacement variants, where the LightGCN propagator in NCL~\cite{ImprovingGraphLin2022}, SimGCL~\cite{SimGCLYu2022}, and LightCCF~\cite{UnveilingContrastiveZhang2025} is replaced by EQUIP.

\paragraph{Implementation.}
All methods use RecBole~\cite{recbole[1.0]}. Hyperparameters are tuned on validation data; training stops after 50 epochs without improvement in validation MRR@10, and the best validation checkpoint is tested~\cite{meng2026cedar,hu-etal-2026-eltlm,song2026codespecinterpretablespectrumtomoleculargraphtranslation,liu2026outcomesstepsreliablesuccessaware,liu2026todoevolvelearningarchitectagent,chen-etal-2026-gendis}. Results average at least five random-seed runs~\cite{zhang2026thinking,zhang2026beyond}. Controlled evaluation fixes all factors except the investigated component~\cite{he2026localsearchbench,he2026vistahop}.

\subsection{Overall Recommendation Performance}
\label{sec:overall_performance}

Table~\ref{tab:results} shows that EQUIP surpasses LightGCN on all four datasets, improving MRR@10 by $25.39\%$--$35.95\%$ and NDCG@10 by $23.12\%$--$37.43\%$, while outperforming the standalone baselines. Replacing the LightGCN propagator in NCL, SimGCL, and LightCCF improves every dataset--metric pair by $16.77\%$--$38.08\%$, confirming that EQUIP is complementary to their unchanged objectives and auxiliary modules. Figure~\ref{fig:loss_curve} further shows faster optimization: EQUIP stops at epochs $376$ vs. $1280$ on Amazon-kindle and $214$ vs. $489$ on Tmall, consistent with improved conditioning.

\subsection{Do PCO Quantities Predict Factorized Training?}
\label{sec:pco_validation}

Figure~\ref{fig:theory_to_practice_validation} evaluates PCO at two levels: the upper row verifies the closed-form initialization quantities, while the lower row tests their downstream predictive value across six backbones.
For the latter, $r_{\mathrm{prior}}$ denotes the mean normalized absolute propagator overlap;
$\rho_{\mathrm{rank}}^{0,10}$ and $q_{\mathrm{sign}}^{0,T}$ measure initialization-to-epoch-10 rank persistence and initialization-to-final
margin-sign retention for non-negligible sampled pairs; $\rho_{\Gamma,d}$ is the Spearman correlation between row-wise pressure
and node degree; $\mathrm{Iso}(Z)$ and $\mathrm{TailPer@10}$ measure embedding isotropy and long-tail exposure;
and $\log\kappa_{\mathrm{proxy}}$, $v_{\mathrm{loss}}$, and $Epoch_{95\%}$ measure sampled conditioning, normalized loss-decrease velocity, and the epoch reaching 95\% of the run's best validation MRR@10.

\begin{table*}[t]
\centering
\fontsize{8}{10}\selectfont
\setlength{\tabcolsep}{3.7pt}
\newcommand{\std}[1]{\textsubscript{\scriptsize\textpm{}#1}}
\begin{tabular}{l|ccccccc}
            \noalign{\hrule height 0.8pt}

            \textbf{Propagator variant}
            & \textbf{Pr.}
            & $\boldsymbol{\rho_{\Gamma,\pi}}\boldsymbol{\downarrow}$
            & $\boldsymbol{\kappa_{10^{-6}}}\boldsymbol{\downarrow}$
            & $\boldsymbol{S_{\mathrm{ref}}}\boldsymbol{\downarrow}$
            & \textbf{AvgPop@10}
            & \textbf{MRR@10$\uparrow$}
            & \textbf{NDCG@10$\uparrow$}
            \\

            \hline

            $\mathcal{N}\!\left(P(R)\right)$
            \textit{(raw inter-type)}
            & 0
            & 0.5552\std{0.0102}
            & 2247\std{13.4}
            & 62{,}264\std{122.1}
            & 662.7\std{11.9}
            & 0.2142\std{0.0035}
            & 0.1155\std{0.0023}
            \\

            $\mathcal{N}\!\left(P(A_{\mathrm d})\right)$
            \textit{(degree norm; w/o polar)}
            & 0
            & 0.2367\std{0.0042}
            & 2016\std{13.6}
            & 56{,}289\std{181.2}
            & 512.1\std{9.2}
            & 0.2457\std{0.0021}
            & 0.1317\std{0.0015}
            \\

            $\mathcal{N}\!\left(P(A_\pi)\right)$
            \textit{(sampler norm; w/o polar)}
            & 0
            & 0.1401\std{0.0036}
            & 2033\std{22.4}
            & 56{,}441\std{109.3}
            & 485.5\std{8.4}
            & 0.2536\std{0.0036}
            & 0.1322\std{0.0025}
            \\

            $\mathcal{N}\!\left(
                P(\mathcal{Q}_{\eta}(A_{\mathrm d}))
            \right)$
            \textit{(w/ degree marginals)}
            & 0
            & 0.2331\std{0.0043}
            & 1998\std{20.1}
            & 52{,}367\std{136.7}
            & 494.5\std{6.7}
            & 0.2533\std{0.0026}
            & 0.1343\std{0.0012}
            \\

            $\mathcal{N}\!\left(
                P(\mathcal{Q}_{\eta}(A_{\widetilde\pi}))
            \right)$
            \textit{(w/ mismatched marginals)}
            & 0
            & 0.2521\std{0.0047}
            & 2414\std{24.0}
            & 57{,}155\std{201.4}
            & 545.7\std{5.4}
            & 0.2453\std{0.0025}
            & 0.1310\std{0.0021}
            \\

            \hline

            $\mathcal{N}\!\left(P(B_\eta)+0.05I_n\right)$
            \textit{(w/ identity)}
            & 0.1103\std{0.0013}
            & 0.2047\std{0.0026}
            & 1817\std{13.7}
            & 59{,}640\std{222.7}
            & 475.5\std{4.7}
            & 0.2693\std{0.0023}
            & 0.1364\std{0.0022}
            \\

            $\mathcal{N}\!\left(P(B_\eta)+0.10I_n\right)$
            \textit{(w/ identity)}
            & 0.1321\std{0.0010}
            & 0.2167\std{0.0034}
            & 1780\std{22.9}
            & 58{,}573\std{213.1}
            & 491.7\std{3.1}
            & 0.2678\std{0.0034}
            & 0.1357\std{0.0024}
            \\

            $\mathcal{N}\!\left(P(B_\eta)+0.20I_n\right)$
            \textit{(w/ identity)}
            & 0.1418\std{0.0014}
            & 0.2289\std{0.0026}
            & \textbf{1644}\std{14.7}
            & 56{,}710\std{124.6}
            & 541.4\std{6.0}
            & 0.2569\std{0.0026}
            & 0.1346\std{0.0027}
            \\

            \hline

            $\boldsymbol{\mathcal{N}\!\left(P(B_\eta)\right)}$
            \textbf{(full EQUIP)}
            & 0
            & \textbf{0.1217}\std{0.0031}
            & 1829\std{30.1}
            & \textbf{50{,}732}\std{104.8}
            & \textbf{460.5}\std{5.4}
            & \textbf{0.2814}\std{0.0054}
            & \textbf{0.1459}\std{0.0026}
            \\
            \noalign{\hrule height 0.8pt}
        \end{tabular}
\caption{
        Controlled decomposition of EQUIP.
        All propagators are operator-norm matched, and
        $S_{\mathrm{ref}}$ uses one common validation threshold
        for every variant.
    }
\label{tab:equip_controlled_ablation}
\end{table*}

\noindent\textbf{Findings.}
The initialization predictions are numerically recovered: the predicted and empirical priors have Pearson correlation $0.9996$, the measured row-wise gradient energies align with $\Gamma_a(P)$, and the predicted and empirical tangent spectra nearly overlap. Across six backbones, $r_{\mathrm{prior}}$ has descriptive Spearman correlation $0.986$ with both rank persistence and sign retention; stronger degree--pressure coupling is associated with lower $\mathrm{Iso}(Z)$ and $\mathrm{TailPer@10}$ (both $-1.0$); and $\log\kappa_{\mathrm{proxy}}$ correlates with $v_{\mathrm{loss}}$ and $Epoch_{95\%}$ by $-1.0$ and $1.0$, respectively. EQUIP has a neutral prior, the weakest degree coupling, the flattest active spectrum, and the fastest optimization. With six propagators, these correlations remain descriptive rather than inferential, but extend initialization validation to persistent rankings, learned embedding structure, long-tail exposure, and optimization speed.

\subsection{Controlled Analysis of EQUIP}
\label{sec:equip_ablation}

\paragraph{Component-wise decomposition.}
On Douban-book, we isolate EQUIP's three design choices with $\mathcal Q_\eta(X)=X(X^\top X+\eta I)^{-1/2}$ and operator-norm matching $\mathcal N(X)=X/\|X\|_2$. Besides the sampler-normalized $A_\pi$, we test degree normalization $A_{\rm d}$, deliberately mismatched marginals $A_{\widetilde\pi}$, and identity perturbations; all variants share initialization, triplets, optimization, and evaluation. In Table~\ref{tab:equip_controlled_ablation}, Pr. is the mean absolute initialization prior, $\rho_{\Gamma,\pi}$ measures pressure--exposure coupling, $\kappa_{10^{-6}}$ is the effective condition number, and $S_{\rm ref}$ records when the common validation-MRR threshold is first reached.

All purely inter-type variants retain zero prior, whereas identity components introduce nonzero priors and progressively reduce accuracy. Sampler-aware normalization yields the weakest pressure--exposure coupling, outperforming degree-based and mismatched normalization. Adding the polar map to $\mathcal N(P(A_\pi))$ improves conditioning, convergence, and ranking quality; conversely, the identity variants show that a smaller condition index alone is insufficient when the prior and pressure allocation are uncontrolled. Full EQUIP achieves the best MRR/NDCG and lowest AvgPop@10, supporting the three complementary principles.

\paragraph{Representation-preserving conditioning control.}
To isolate optimization geometry from representational capacity, let $P_0=P(A_\pi)$, $T_t=\operatorname{blkdiag}((A_{\pi}A_\pi^\top+\eta I_M)^{-t/2},(A_\pi^\top A_\pi+\eta I_N)^{-t/2})$, and $P_t=P_0T_t$. Since $T_t$ is invertible, $\{P_tZ\}=\{P_0W\}$, so all $t$ share exactly the same rank-$d$ score class. We optimize $\mathcal L_t(Z)=\mathcal L_{\rm rank}(P_tZ)+\frac{\lambda}{2}\|T_tZ\|_F^2$ from $Z_{t,0}=T_t^{-1}W_0$, which gives $\mathcal L_t(Z)=\mathcal L_0(T_tZ)$ and $P_tZ_{t,0}=P_0W_0$; hence feasible scores, regularization, initial predictions, minibatches, and optimizer settings are matched. Numerically, $\delta_{\rm init},\delta_{\rm obj}<10^{-6}$ in all runs.

\begin{table}[t]
\centering
\small
\setlength{\tabcolsep}{2.5pt}
\newcommand{\std}[1]{\textsubscript{\scriptsize\textpm{}#1}}
\begin{tabular}{lccc}
            \toprule

            \textbf{Coordinates}
            & $\boldsymbol{\kappa_{\rm GN}}\boldsymbol{\downarrow}$
            & $\boldsymbol{S_{\rm ref}}\boldsymbol{\downarrow}$
            & \textbf{MRR@10$\uparrow$}
            \\

            \midrule

            Anti-eq. $t=-.5$ (Exact)
            & 2458\std{11.2}
            & 61{,}845\std{102.7}
            & 0.2454\std{0.0026}
            \\

            Base $t=0$ (Exact)
            & 2019\std{14.3}
            & 56{,}467\std{127.4}
            & 0.2508\std{0.0021}
            \\

            Half-eq. $t=.5$ (Exact)
            & 1934\std{15.7}
            & 53{,}464\std{131.4}
            & 0.2637\std{0.0018}
            \\

            Polar-eq. $t=1$ (Exact)
            & 1847\std{12.3}
            & 51{,}094\std{154.4}
            & 0.2726\std{0.0025}
            \\

            Native EQUIP
            & \textbf{1832}\std{14.8}
            & \textbf{50{,}735}\std{114.5}
            & \textbf{0.2797}\std{0.0033}
            \\

            \bottomrule
        \end{tabular}
\caption{
        Representation-preserving conditioning control.
        All Exact variants have identical feasible scores,
        regularization, initial predictions, minibatches,
        and optimizer settings.
        $\kappa_{\mathrm{GN}}$ is measured at the matched initialization.
        Native EQUIP is included as an end-to-end reference.
    }
\label{tab:representation_preserving_control}
\end{table}

Table~\ref{tab:representation_preserving_control} exhibits a monotonic response as the same score model is progressively equalized.
Relative to the exact base parameterization, exact polar equalization reduces
$\kappa_{\mathrm{GN}}$ by $8.5\%$ and $S_{\mathrm{ref}}$ by $9.5\%$, while improving MRR@10 from $0.2508$ to $0.2726$.
Anti-equalization reverses all three trends, providing a directional negative control.
Moreover, the exact polar variant recovers $75.4\%$ of the MRR gain of native EQUIP over the exact base and nearly matches its conditioning and convergence.
These results establish a causal optimization effect independent of representational capacity, while the remaining gap to native EQUIP reflects its native initialization and regularization geometry.

\section{Related Work}

\noindent\textbf{Explaining graph propagation in CF.}
Early graph-based recommenders employ neighborhood aggregation to enrich user and item embeddings with local collaborative signals~\cite{NeuralGraphWang2019}.
LightGCN shows that fixed linear propagation without feature transformations or nonlinearities can provide a strong recommendation backbone~\cite{LightGCNHe2020}.
Subsequent studies explain graph propagation through graph-signal smoothing, spectral filtering, and continuous-depth dynamics~\cite{OnManipulatingSignalsGuo2023,DoWeReallyNeedGraphConvolutionZhang2024}.
These studies characterize signals retained, mixed, or suppressed by the graph operator. PCO explains how a fixed propagator conditions initialization, early gradient allocation, and optimization geometry.
Sequential recommendation also studies frequency-enhanced intent contrastive learning~\cite{FICLRec} and smoothed intent learning~\cite{SILRec}.
Federated recommendation studies evolving preferences~\cite{zhang2026learning} and preference distributions~\cite{zhangbeyond} \citep[for retrieval, see][]{zhang2026lorentzprefixentailmentcones,zhang2026preference,jiang2026think}.

\noindent\textbf{Improving standard graph propagation.}
SGL~\cite{SGLWu2021}, SimGCL~\cite{SimGCLYu2022}, NCL~\cite{ImprovingGraphLin2022}, SCCF~\cite{UnifyingGraphWU2024}, and LightCCF~\cite{UnveilingContrastiveZhang2025} retain a LightGCN-style backbone with contrastive, regularized, or alternative learning objectives.
Propagation-rule modifications include UltraGCN's constraint-based simplification~\cite{UltraGCNMao2021}, JGCF's polynomial graph filtering~\cite{OnManipulatingSignalsGuo2023}, LightGODE's continuous propagation~\cite{DoWeReallyNeedGraphConvolutionZhang2024}, and LightGCN++'s reweighted normalization~\cite{RevisitingLightGCNLee2024}.
These methods apply a data-dependent operator $P$ before optimizing trainable factors with a recommendation objective. EQUIP's PCO-derived plug-and-play propagator neutralizes the initialization prior, normalizes sampler exposure, and equalizes active relational modes without changing the objective.

\section{Conclusion}
This paper introduced Propagator-Conditioned Optimization, an optimization-level framework for fixed-propagator collaborative filtering.
PCO characterizes how the propagator shapes pre-learning margins, early row-wise gradient pressure, and joint ranking geometry.
Guided by these insights, we developed EQUIP using prior-neutral support, sampler-aware normalization, and regularized polar equalization.
Theory and experiments validate these predictions and show that EQUIP improves conditioning, convergence, and recommendation accuracy across backbones, including under representation-preserving controls.

\section*{Acknowledgments}
This work was supported in part by the National Natural Science Foundation of China (Grant No. 62506348), the Natural Science Foundation of Anhui Province (Grant No. 2508085QF211), the New Generation Artificial Intelligence-National Science and Technology Major Project (Grant No. 2025ZD0122601), the Fundamental Research Funds for the Central Universities (Grant No. WK2292026001), the CCF-1688 Yuanbao Cooperation Fund (NO.CCF-Alibaba2026001), and the iFLYTEK Project.

\bibliography{reference}

\end{document}